\documentclass[a4paper,onecolumn,11pt,unpublished]{quantumarticle}
\pdfoutput=1
\usepackage[utf8]{inputenc}
\usepackage[english]{babel}
\usepackage[T1]{fontenc}
\usepackage{amsmath}
\usepackage{hyperref}
\usepackage{xcolor}

\usepackage{algorithm}
\usepackage{algpseudocode}

\usepackage{tikz}
\usepackage{booktabs}
\usepackage{quantikz}
\usepackage{amsfonts}
\usepackage{multirow}
\usepackage{multicol}
\usepackage{pdflscape}
\usepackage{silence}
\usepackage{subcaption}
\usepackage{amsthm}
\usepackage[numbers,sort&compress]{natbib}

\newcommand{\tourpanel}[3]{%
    \begin{subfigure}[t]{0.24\linewidth}
        \centering
        \IfFileExists{figs/#1/#2.pdf}{%
            \includegraphics[width=\linewidth]{figs/#1/#2.pdf}%
        }{%
            \fbox{%
                \parbox[c][0.10\textheight][c]{0.50\linewidth}{%
                    \centering \scriptsize
                    Missing visualization\\
                    \texttt{#1/#2.pdf}%
                }%
            }%
        }%
        \caption{#3}
        \label{fig:#1-#2}
    \end{subfigure}%
}

\newcommand{\tourvisualizations}[1]{%
    \clearpage
    \begin{figure}[p]
        \centering
        \begin{minipage}[c][0.82\textheight][s]{\linewidth}
            \centering

            \tourpanel{#1}{OPT}{OPT}
            \hfill
            \tourpanel{#1}{PNN-T}{PNN-T}
            \hfill
            \tourpanel{#1}{PNN-30}{PNN-30}
            \hfill
            \tourpanel{#1}{PNN-500}{PNN-500}

            \vfill

            \tourpanel{#1}{EQC-D1}{EQC-D1}
            \hfill
            \tourpanel{#1}{EQC-D2}{EQC-D2}
            \hfill
            \tourpanel{#1}{EQC-D3}{EQC-D3}
            \hfill
            \makebox[0.24\linewidth]{}

            \vfill
        \end{minipage}

        \caption{Visualizations for \texttt{#1}.}
        \label{fig:#1}
    \end{figure}
    \clearpage
}

\newif\ifsupp
\supptrue 

\newif\ifarxivpreprint
\arxivpreprinttrue

\begin{document}

\title{Nearest-Neighbor-Like Behavior of the Equivariant Quantum Circuit}

\author{Jonathan TEO}
\email{jrteo.2022@smu.edu.sg}
\orcid{0009-0001-2132-9900}

\author{Xin Wei LEE}
\email{xwlee@smu.edu.sg}
\orcid{0000-0002-8509-8697}

\author{Hoong Chuin LAU}
\email{hclau@smu.edu.sg}
\thanks{Corresponding author}
\orcid{0000-0002-5326-411X}

\affiliation{School of Computing and Information Systems, Singapore Management University, Singapore 178902}

\maketitle

\begin{abstract}
    We present empirical evidence that the \textit{Equivariant Quantum Circuit} (EQC) for solving the TSP does not exhibit a robust advantage over a classical \textit{Probabilistic Nearest Neighbor} (PNN) algorithm. The original EQC work reported near-optimal performance on TSP instances $\leq 20$ nodes. Despite strong interest since its publication, we find that EQC's performance at depth 1 is closely matched by a PNN baseline in terms of optimality gap on both TSP instances with uniform node locations, as well as TSPLIB instances up to 350 nodes. Under strict time limit constraints, EQC can be competitive with, and sometimes outperform, time-restricted PNN. However, this advantage disappears when PNN is given additional sampling budget, with higher-budget PNN variants attaining lower optimality gaps on TSPLIB instances. On a set of handcrafted adversarial TSP instances designed to expose local decision making, the tours produced by EQC at depths $1$ to $3$ are not statistically distinguishable from those produced by PNN variants. These results suggest that the EQC for TSP largely exhibits nearest-neighbor-like greedy behavior, and that increasing circuit depth up to $3$ does not remove its local decision-making bias.
\end{abstract}
\section{Introduction} \label{sect:intro}

\textit{Neural Combinatorial Optimization} (NCO) uses \textit{Deep Reinforcement Learning} (DRL) to approximate solutions to Combinatorial Optimization problems \cite{bello-nco-2016, vinyals2017pointernetworks}. The EQC was the first application of Quantum RL to NCO. The design of the EQC creates a similar encoding for isomorphic graphs \cite{Skolik2022EquivariantQC}, which is highly similar to the design properties of classical NCO algorithms that respect graph structures through message passing and attention \cite{kool2019attentionlearnsolverouting, dai2018learningcombinatorialoptimizationalgorithms, kaempfer2019learningmultipletravelingsalesmen}. 

Skolik et al. (2023) introduced the Equivariant Quantum Circuit (EQC) for TSP. They showed that using a \textit{Symmetry Preserving Ansatz} (SPA) for TSP instances would reduce the number of trainable parameters, and as a proof of concept, reported near-optimal tours using only two scalar parameters for TSP instances of up to 20 nodes. In their design, initial operations applied to the circuit are invariant with respect to graph isomorphisms \cite{Skolik2022EquivariantQC}. This also serves as a starting point of our work. More recently, Kruse et al. (2024) presented a more general version of this framework by generalizing QRL to solve Combinatorial Optimization problems in general by formulating each problem in its \textit{Quadratic Unconstrained Binary Optimization} (QUBO) formulation. Their \textit{sge-sgv} ansatz is highly similar to the EQC with only two parameters per ansatz layer, but demonstrated that the QRL agent learns near-optimal policies on other Combinatorial Optimization problems such as \textit{Weighted-MaxCut}, \textit{Knapsack} and the \textit{Unit Commitment Problem} \cite{Kruse_2024_HEA}.

Teo et al. (2025) extend the analysis of the EQC by introducing a \textit{Size-Invariant Grid Search} (SIGS) over the Depth-1 EQC parameter space. This showed that Depth-1 EQC can be evaluated on TSP instances up to $350$ nodes, and that the parameter $\gamma$ effectively controls the number of nearest neighbors explored by the agent at each step of the tour \cite{teo2025depth1eqc}.

This observation motivates the central question of the work: whether the tours produced by the EQC reflect more global decision-making,  or whether they mainly resemble nearest-neighbor-style greedy heuristics. To investigate this, we compare the EQC against a \textit{Probabilistic Nearest Neighbor} (PNN) baseline, which constructs tours by sampling unvisited nodes with probabilities determined by their distance from the current last node. Since PNN is stochastic, we evaluate it under both time-restricted and sampling-restricted budgets. 

On uniform Euclidean TSP instances of sizes $5$ to $350$ and 52 symmetric TSPLIB instances up to size $350$, we find that the EQC is competitive under strict time constraints and can outperform time-restricted PNN. However, this advantage disappears when PNN is given additional sampling budget. In particular, higher-budget PNN variants attain lower mean optimality gaps on TSPLIB instances. Additionally, on handcrafted adversarial TSP instances of sizes $10$ to $14$, designed to expose local decision-making failures, the tours produced by EQC at depths $1$ to $3$ are not statistically distinguishable from those produced by PNN variants. These results suggest that the EQC for TSP exhibits nearest-neighbor-like greedy behavior, and that increasing circuit depth up to $3$ does not remove this local decision-making bias.

\section{Background}
We review the relevant background for EQC-based QRL for TSP, discussed in \cite{Skolik2022EquivariantQC} and \cite{teo2025depth1eqc}.

\subsection{Markov Decision Process for TSP} \label{sect:background-methodology-mdp}
The \textit{Markov Decision Process} (MDP) for TSP follows from Skolik et al. (2023) \cite{Skolik2022EquivariantQC} and Teo et al. (2025) \cite{teo2025depth1eqc}. Given a fully connected, undirected TSP instance of size $n$, the MDP \textit{state} is a tuple $(s,t)$, where $s \in \{0,\pi\}^n$ denotes a one-hot encoding for which nodes have been visited in a graph and $t$ ($1\leq t\leq n, s_t = 0$) denotes the agent's current node index. The state $s_i = \pi$ for unexplored nodes, and $s_i = 0$ for explored nodes. An \textit{action} of the MDP is an unexplored node index $a$ ($1\leq a \leq n$, where $s_a = \pi$), denoting the next index explored by the agent. At each step, the \textit{reward} is the negative increase in the tour length, measured by Euclidean distance. A \textit{step} represents a transition from the current state $(s,t)$, taking action $a$ to reach state $(s',a)$. An \textit{episode} is thus a sequence of \textit{steps} that constructs the TSP tour through the $n$ nodes.

\subsection{Equivariant Quantum Circuit (EQC)} \label{sect:eqc}
\begin{figure}[!t]
    \centering
    \resizebox{\columnwidth}{!}{%
        \input{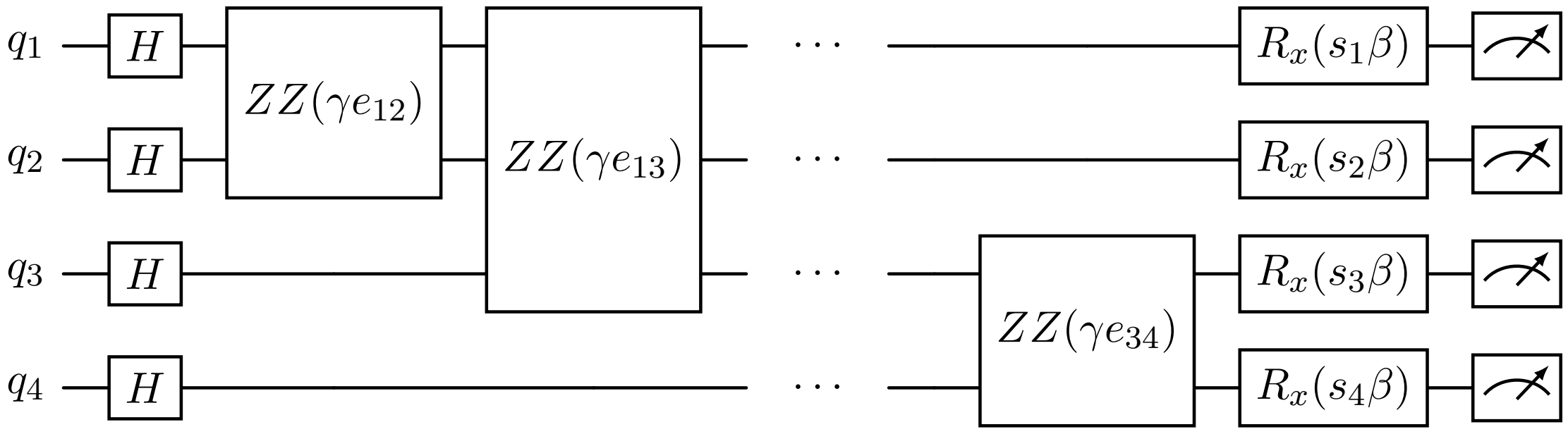}
    }
    \caption{Equivariant Quantum Circuit (EQC) (Depth 1). $\gamma$ and $\beta$ are trainable parameters. Each qubit $q_i$ corresponds to the node $i$. So an $n=4$ qubit system can serve as a PQC for TSP-4 instances. In the diagram, $s_i$ denotes the one-hot encoding $s$ (see Section \ref{sect:background-methodology-mdp}), and $e_{ij}$ denotes a scaled Euclidean distance between nodes $i$ and $j$.}
    \label{fig:eqc-diagram}
\end{figure}
The EQC \cite{Skolik2022EquivariantQC} is a Parameterized Quantum Circuit design that has a one-to-one mapping between qubits and TSP nodes. In other words, an $n$ qubit system is only able to handle TSP instances of size $n$. The parameter $\gamma$ is shared across all $ZZ$-gates, while $\beta$ is shared across all $R_x$ gates. Because these parameters are shared, the resultant encoding is invariant to permutations of nodes, and isomorphic graphs produce the same encoding. Measurements are recorded with the $ZZ = Z\otimes Z$ observable.

\subsection{Quantum Deep Q Learning} \label{sect:background-quantum-dqn}
Traditionally, in the EQC-based QRL framework, the RL state modifies the EQC's rotation parameters. Since the EQC is treated as a value-function approximator, we use it to compute the Q-value of taking action $a$ in the RL state $(s,t)$. For an EQC of depth $p$, we optimize $\gamma_1,\dots,\gamma_p$ and $\beta_1,\dots,\beta_p$ by minimizing the temporal difference loss \cite{Skolik2022EquivariantQC}. However, because of the full entanglement of the EQC, we found in our previous work that training the EQC at depths $2,3$ or $4$ does not improve the model's performance over training at depth $1$ \cite{teo2025depth1eqc}.

\subsection{Size-Invariant Grid Search (SIGS)} \label{sect:background-sigs}
SIGS is a training optimization for QRL which is able to run simulation of TSP instances of up to $350$ nodes at Depth 1 \cite{teo2025depth1eqc}. We previously showed that optimization over $\beta$ is not required at Depth 1, and setting any value of $\sin(\pi\beta)<0$ would yield good QRL policies for TSP. Therefore, the search space at Depth $1$ only depends on $\gamma$, where gradient optimization (Section \ref{sect:background-quantum-dqn}) is effectively finding the best value $\gamma$ in the range $\gamma \in (0,1.7)$ using a grid search, with a step size of $\Delta\gamma = 0.1$. The authors were able to achieve a mean optimality gap within $0.005$ of the RL trained model on a held out test set at TSP size $100$, along with a 96.4\% time reduction in comparison to the Quantum Deep Q Learning discussed in the section above.  

\section{Simulation Design} \label{sect:exp-design}

\subsection{Probabilistic Nearest Neighbor (PNN) Baseline} \label{sect:exp-design-pnn}
\subsubsection{Definition}
\begin{figure}
    \centering
    \includegraphics[width=0.8\linewidth]{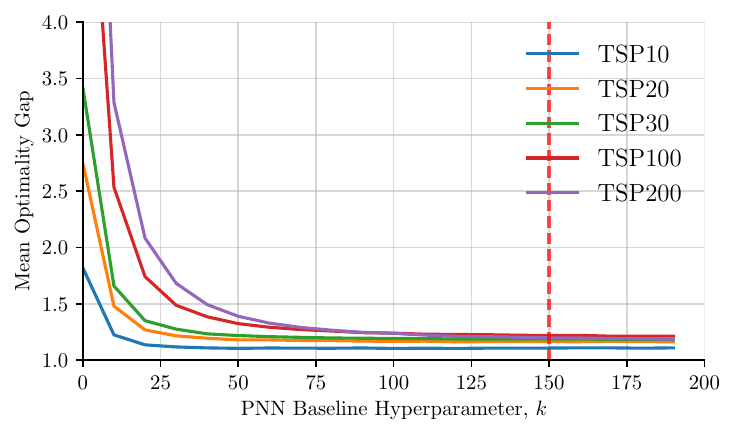}
    \caption{Ablation on the value of $k$ for PNN Baseline.}
    \label{fig:pnn-best-k}
\end{figure}

Given the current node $t$ and a set of unexplored nodes $\cal A$, an unexplored node $a \in {\cal A}$ is chosen with probability 
\begin{equation}
    \mathbb{P}(a|t) = \frac{\exp(-d_{ta}k)}{\sum_{v \in {\cal A}} \exp(-d_{tv}k)},
\end{equation}
where $d_{ij}$ denotes the Euclidean distance between nodes $i$ and $j$. We pick $k = 150$, since in an ablation over $k$ on TSP-10, TSP-20, TSP-30, TSP-100 and TSP-200 (not shown here) the mean optimality gap saturates for $k\geq 120$ (see Fig.~\ref{fig:pnn-best-k}).

\subsubsection{Evaluation Budget for PNN}
Since PNN is a stochastic policy, its performance depends on the number of tours sampled. We therefore compare the EQC against two variants of PNN:
\begin{enumerate}
    \item \textit{Time-Restricted} PNN Baseline (PNN-T). In this setting, the wall-clock time used by PNN to evaluate a dataset is limited to the wall-clock time used by EQC on the same dataset. This evaluates whether EQC provides an advantage under the same computational budget.
    \item \textit{Iteration-Restricted} PNN Baseline (PNN-$x$). In this setting, PNN is executed for exactly $x$ tours per instance, and we take the best tour among these $x$ samples. For example, PNN-30 samples 30 tours per instance, while PNN-500 samples 500 tours per instance.
\end{enumerate}

\noindent These two evaluation strategies are meant to separate the effect of computational cost from the effect of additional stochastic sampling.

\subsection{Experimental Setup}
We evaluate the EQC and PNN baselines on three types of Euclidean TSP instances, each in its own dataset. Our findings for each of these datasets are outlined in Section \ref{sect:exp-results}.
\begin{enumerate}
    \item $1000$ uniformly generated Euclidean TSP instances of a single size. For each size from TSP-5, TSP-10, TSP-20, up to TSP-350 (total 36 datasets), we analyze how the mean optimality gap of Depth-1 EQC and PNN-Baselines changes as TSP-size increases.
    \item $52$ symmetric TSPLIB instances with sizes at most $350$. This tests whether the behavior observed on uniform TSP instances also holds on structured benchmark instances.
    \item $10$ adversarial Euclidean TSP instances, with sizes ranging from $10$ to $14$. These instances are designed to fool nearest-neighbor-like policies into making locally attractive early decisions that later induce large detours. This allows us to test whether the EQC, including deeper circuits (depths $2$ and $3$), exhibits behavior that is meaningfully different from nearest-neighbor-like policies.
\end{enumerate}
\subsection{Evaluation Metrics} \label{sect:exp-design-metrics}
For TSP instance $x$, let $\text{ALG}(x)$ be the tour length produced by an algorithm and let $\text{OPT}(x)$ be the optimal tour length. We define the optimality gap as
\begin{equation}
    \text{Gap}(x) = \frac{\text{ALG}(x)}{\text{OPT}(x)}.
\end{equation}
For a dataset ${\cal D}$, we report the mean gap and max gap as follows:
\begin{align}
    \text{Mean Gap} &= \frac{1}{|{\cal D}|}\sum_{x\in {\cal D}}\text{Gap}(x), \label{eq:mean-gap} \\
    \text{Max Gap} &= \max_{x\in {\cal D}}\text{Gap}(x). \label{eq:max-gap}
\end{align}
When comparing EQC and PNN on the same set of instances, we report the difference in mean gap, $\Delta = \text{Mean Gap}_{\text{EQC}} - \text{Mean Gap}_{\text{PNN}}$, so that $\Delta < 0$ means the EQC produces shorter tours on average. We additionally perform two-sided paired $t$-tests on the instance-level gaps to determine whether the observed differences are statistically significant.
\subsection{EQC Training}
We adopt different strategies for training a Depth-1 EQC and EQCs at Depths 2 and 3.

\vspace{1em}
\noindent For the Depth-1 EQC, we follow the SIGS approach (Section \ref{sect:background-sigs}) \cite{teo2025depth1eqc}. The key observation from this work is that effective Depth-1 EQC policies lie in a compact parameter region, largely invariant across TSP sizes. Therefore, instead of training the Depth-1 EQC using reinforcement learning, we fix $\beta = 1.01$ satisfying $\sin(\pi\beta)<0$ and perform a grid search over $\gamma \in[0.1,1.7]$ with $\Delta\gamma = 0.1$.
For each value of $\gamma$, we evaluate the greedy policy induced by the EQC on the validation set and compute its mean optimality gap, and select the value $\gamma^*$ that achieves the lowest mean validation gap:
\begin{equation}
    \gamma^* = \arg \min_\gamma \frac{1}{|{\cal D}_{\text{val}}|} \sum_{x\in {\cal D}_{\text{val}}}\text{Gap}(x;\gamma).
\end{equation}
The selected parameter $\gamma^*$, together with the fixed value of $\beta$ is then used for evaluation on the test set. This avoids gradient-based reinforcement learning at Depth $1$ and substantially reduces the cost of parameter selection \cite{teo2025depth1eqc}.

\vspace{1em}
\noindent For EQCs of Depths 2 and 3, SIGS is not applicable. We therefore train these models using the standard DQN-based QRL procedure (outlined in Section \ref{sect:background-quantum-dqn}). For an EQC of depth $p$, the trainable parameters are 
\begin{equation}
    \theta_p = (\gamma_1,\gamma_2,\cdots, \gamma_p, \beta_1,\beta_2,\cdots, \beta_p).
\end{equation}
We restrict reinforcement-learning training of deeper EQCs to smaller TSP sizes because the simulation cost increases rapidly with circuit depth.

\vspace{1em}
\noindent If we require DQN-based training, the train set contains $500$ uniformly sampled TSP instances for that particular TSP size. For both SIGS and DQN-based training, the validation set contains $100$ uniformly sampled instances for sizes $5$ to $15$, 50 instances for sizes $16$ to $30$ and $30$ instances for sizes $31$ to $350$.
\section{Empirical Results of Simulations} \label{sect:exp-results}

\subsection{Uniformly Generated Euclidean TSP Instances up to 350 nodes} \label{sect:uniform}

\begin{figure}[t]
    \centering
    \includegraphics[width=0.8\linewidth]{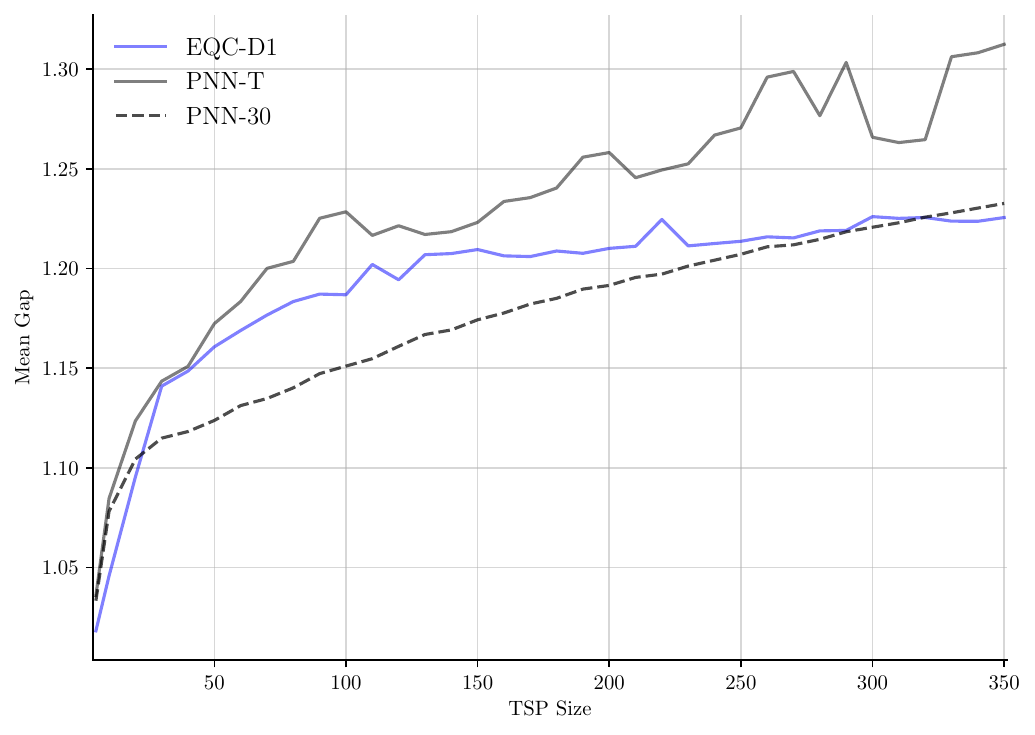}
    \caption{Uniformly Generated Euclidean Instances up to 350 nodes. EQC-D1 was trained using SIGS and evaluated on these datasets. Timing for each evaluation for EQC-D1 was used as an upper bound for the time-restricted PNN-T. PNN-30 is the iteration-restricted PNN evaluated on each instance $30$ times. }
    \label{fig:uniform}
\end{figure}
Figure~\ref{fig:uniform} reports the mean optimality gap of the Depth-1 EQC against two PNN baselines---the time-restricted PNN-T and the iteration-restricted PNN-30---on uniformly generated Euclidean instances of sizes 5 to 350, averaged over 1000 instances per size. All three methods coincide on the smallest instances, rising sharply from a near-optimal gap at size 5 before flattening as the instance size grows.

\vspace{1em}
\noindent The curves then settle into a consistent ordering. PNN-T attains the largest gaps throughout, and its disadvantage relative to the EQC widens with instance size, reaching roughly $0.087$ at sizes approaching 350 (averaged over the 36 sizes, $\bar{\Delta} = -0.038$, i.e.\ the EQC has the lower gap; largest difference $\max|\Delta| = 0.087$ at TSP-350). Under a matched wall-clock budget, then, the Depth-1 EQC is competitive with and slightly better than a probabilistic nearest-neighbor policy.

\vspace{1em}
\noindent This advantage is specific to the time budget, however. When the same probabilistic policy is instead granted a fixed budget of 30 tours per instance (PNN-30), it tracks the EQC closely across the entire size range---sitting marginally below it through the mid-range sizes and converging with it near 350 ($\bar{\Delta} = +0.017$, i.e.\ PNN-30 has the lower gap on average; $\max|\Delta| = 0.324$ at TSP-10). The EQC thus holds no clear edge over a nearest-neighbor sampler once that sampler is allowed a modest number of restarts. The close tracking of the EQC and PNN curves across all sizes is our first indication that the two explore the solution space in a similar manner.

\subsection{Symmetric TSPLIB Instances with sizes at most 350 nodes} \label{sect:tsplib}
\begin{figure}[t]
    \centering
    \includegraphics[width=0.8\linewidth]{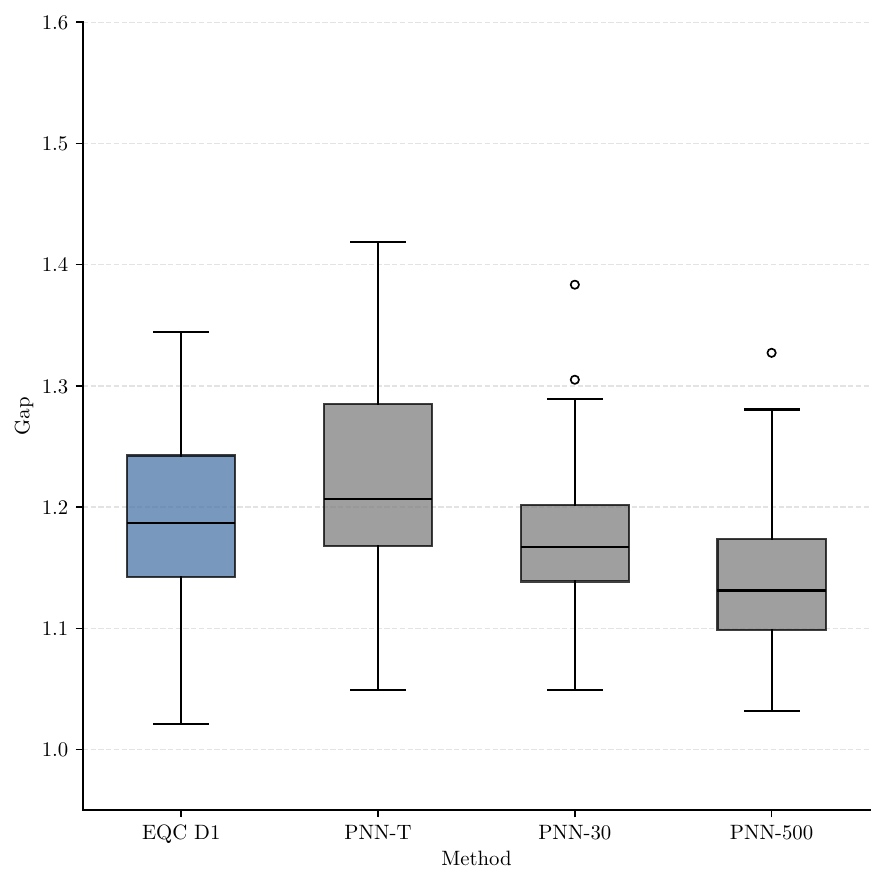}
    \caption{Evaluation of PNN and EQC-D1 on 52 Symmetric TSPLIB Instances of size at most $350$. EQC-D1 was trained using SIGS and evaluated on the TSPLIB instances. Timing for each instance under EQC-D1 was used as an upper-bound for the time-restricted PNN-T. PNN-30 and PNN-500 are iteration-restricted PNN evaluated on each instance $30$ and $500$ times respectively. }
    \label{fig:tsplib}
\end{figure}
We next evaluate the same methods on 52 symmetric TSPLIB instances of size at most 350 (Figure~\ref{fig:tsplib}) (see individual instance gaps in Appendix \ref{appendix:tsplib}). Here the picture depends on the sampling budget granted to PNN. Under the matched time budget, the EQC outperforms PNN-T, achieving a lower mean gap ($1.191$ versus $1.221$, $\Delta = -0.029$, paired $t$-test $p = 0.0342$). This is consistent with the uniform-instance results: when PNN is restricted to the EQC's wall-clock time, the EQC holds a small but statistically significant advantage.

\vspace{1em}
\noindent This advantage disappears once PNN is allowed additional sampling. Against PNN-30 (mean gap $1.172$), the EQC is marginally worse ($\Delta = +0.019$, paired $t$-test $p = 0.098$), and against PNN-500 (mean gap $1.135$) it is worse by a larger and strongly significant margin ($\Delta = +0.056$, paired $t$-test $p = 1.22 \times 10^{-5}$). In other words, the EQC is competitive only under strict time constraints; when the probabilistic baseline is given a larger sampling budget, higher-budget PNN variants attain lower optimality gaps. This suggests that the EQC's advantage stems from evaluating a single deterministic policy quickly rather than from a fundamentally better decision rule, since simply sampling more tours from the PNN policy is enough to overtake it.

\subsection{Adversarial Euclidean TSP instances} \label{sect:adversarial}
\begin{figure}[t]
    \centering
    \includegraphics[width=0.9\linewidth]{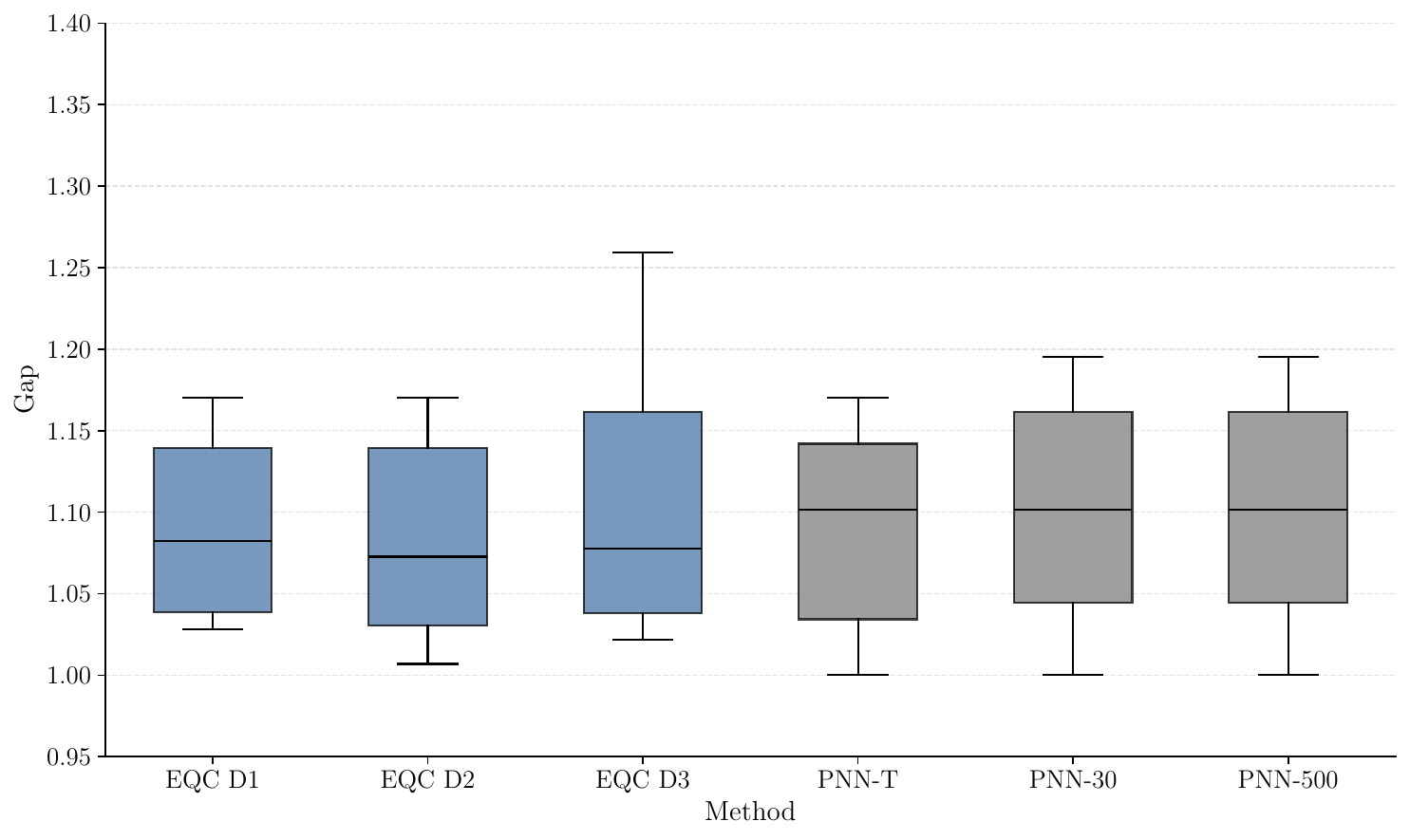}
    \caption{Evaluation of PNN and EQC from Depths 1 to 3 on $10$ Adversarial TSP Instances of sizes from $10$ to $14$ nodes. EQC-D1 was trained using SIGS, while EQC at Depths 2 (EQC-D2) and 3 (EQC-D3) were trained using Quantum Deep Q-Learning and tested on these instances. The time limits for EQC-D1 were used as the upper bound for the time-restricted PNN-T. PNN-30 and PNN-500 are iteration-restricted PNNs of 30 and 500 restarts respectively. The visualization and breakdown of individual instances can be found in Appendix \ref{appendix:adversarial}.}
    \label{fig:adversarial}
\end{figure}
\begin{table}[t]
\centering
\caption{Pairwise paired $t$-test $p$-values between EQC (Depths 1--3) and each
PNN variant on the 10 adversarial instances. All comparisons yield $p > 0.1$,
indicating no statistically significant difference. PNN-30 and PNN-500 return the
same tour on every adversarial instance (Table~\ref{tab:instance-results}), so their
columns coincide.}
\label{tab:adversarial}
\begin{tabular}{lccc}
\toprule
 & PNN-T & PNN-30 & PNN-500 \\
\midrule
EQC D1 & 0.966 & 0.425 & 0.425 \\
EQC D2 & 0.452 & 0.184 & 0.184 \\
EQC D3 & 0.458 & 0.866 & 0.866 \\
\bottomrule
\end{tabular}
\end{table}
To probe whether the EQC's behavior is meaningfully different from a nearest-neighbor heuristic, we evaluate it on 10 handcrafted adversarial instances of sizes 10 to 14 (Figure~\ref{fig:adversarial}). These instances are constructed so that following the locally attractive (nearest-unexplored) node early in the tour forces a large detour later, penalizing purely local decision making.

\vspace{1em}
\noindent On these instances we observe no statistically significant difference between the EQC at depths 1 to 3 and any PNN variant: all pairwise paired $t$-tests yield $p > 0.1$ (Table~\ref{tab:adversarial}). The instance \texttt{u10} (Figure \ref{fig:u10}) is illustrative: every method---PNN-T, PNN-30, PNN-500, and EQC at all evaluated depths---returns the same tour of length $2.106$ against an optimal length of $1.800$, for an identical gap of $1.1701$, because the optimal solution requires the agent to avoid its nearest unexplored neighbor at the first few positions of the tour. While a few instances such as \texttt{circle14} show the EQC occasionally producing shorter tours than PNN at some depths (e.g.\ EQC~D1 at gap $1.072$ versus PNN-T at $1.122$), the variation across depths is large and inconsistent (EQC~D3 reaches $1.259$ on the same instance), and no depth yields a systematic improvement over the aggregate.

\vspace{1em}
\noindent Taken together, these results support our central claim: although the EQC can outperform time-constrained PNN on uniform and TSPLIB instances, this advantage vanishes under adversarial constructions designed to expose local decision making. The EQC does not exhibit a statistically distinguishable advantage over probabilistic greedy policies, and the absence of any depth showing consistent improvement indicates that increasing circuit depth from $1$ to $3$ does not remove the local decision-making bias.
\section{Conclusion} \label{sect:conclusion}

We asked whether the tours produced by the Equivariant Quantum Circuit (EQC) for the TSP reflect global decision making, or whether they mainly resemble those of a nearest-neighbor heuristic. To answer this, we compared the EQC against a Probabilistic Nearest Neighbor (PNN) baseline under two kinds of budget: a time-restricted budget matched to the EQC's wall-clock time (PNN-T), and iteration-restricted budgets of $30$ and $500$ sampled tours per instance (PNN-30 and PNN-500).

On uniformly generated Euclidean instances of sizes $5$ to $350$, the Depth-1 EQC attains lower mean gaps than PNN-T, but PNN-30 tracks it closely across the whole size range (Figure~\ref{fig:uniform}). On $52$ symmetric TSPLIB instances of size at most $350$, the EQC outperforms PNN-T (mean gap $1.191$ versus $1.221$, $p = 0.0342$), its difference to PNN-30 is not significant at the $5\%$ level ($1.172$, $p = 0.098$), and it is significantly worse than PNN-500 ($1.135$, $p = 1.22 \times 10^{-5}$). The EQC's advantage therefore exists only under a strict time budget, which suggests that it comes from evaluating a single deterministic policy quickly rather than from a better decision rule.

On $10$ handcrafted adversarial instances of sizes $10$ to $14$, built so that locally greedy choices lead to long detours, the EQC at depths $1$ to $3$ shows no statistically significant difference from any PNN variant (all paired $t$-test $p > 0.1$, Table~\ref{tab:adversarial}). On \texttt{u10}, every method returns the same suboptimal tour (gap $1.170$). Where the EQC does find a shorter tour than PNN, as on \texttt{circle14}, the improvement is not consistent across depths.

Taken together, these results indicate that the EQC for TSP behaves like a nearest-neighbor heuristic. This is consistent with our earlier finding that the parameter $\gamma$ controls how many nearest neighbors the agent considers at each step \cite{teo2025depth1eqc}, and adding layers up to depth $3$ does not remove this local decision-making bias.

Two limitations qualify these conclusions. First, the adversarial set contains only $10$ instances, so the paired $t$-tests have little statistical power: a $p$-value above $0.1$ means that we found no difference, not that the methods are equivalent. A larger adversarial set, or an equivalence test, would make this claim stronger. Second, the deeper EQCs were trained only on small instances, because the cost of simulating and training them grows rapidly with depth. Whether depths beyond $3$, or training on larger instances, change the picture remains open. Since depth alone does not help, a more promising direction is to change what the circuit sees rather than how deep it is, for example by adding global information about the partial tour to the RL state.

\pagebreak

\bibliographystyle{naturemag}
\bibliography{citations}

@article{bello-nco-2016,
  author     = {Irwan Bello and
                Hieu Pham and
                Quoc V. Le and
                Mohammad Norouzi and
                Samy Bengio},
  title      = {Neural Combinatorial Optimization with Reinforcement Learning},
  journal    = {CoRR},
  volume     = {abs/1611.09940},
  year       = {2016},
  url        = {http://arxiv.org/abs/1611.09940},
  eprinttype = {arXiv},
  eprint     = {1611.09940},
  bibsource  = {dblp computer science bibliography, https://dblp.org}
}

@article{Skolik2022EquivariantQC,
  title={Equivariant quantum circuits for learning on weighted graphs},
  author={Andrea Skolik and Michele Cattelan and Sheir Yarkoni and Thomas B{\"a}ck and Vedran Dunjko},
  journal={npj Quantum Information},
  year={2023},
  volume={9},
  pages={1-15},
  doi= {10.1038/s41534-023-00710-y}
}

@inproceedings{Kruse_2024_HEA,
   title={Hamiltonian-Based Quantum Reinforcement Learning for Neural Combinatorial Optimization},
   booktitle={2024 IEEE International Conference on Quantum Computing and Engineering (QCE)},
   author={Kruse, Georg and Coelho, Rodrigo and Ro{\ss}kopf, Andreas and Wille, Robert and Lorenz, Jeanette Miriam},
   volume={1},
   pages={1617--1627},
   year={2024},
   doi={10.1109/QCE60285.2024.00189}
}

@misc{dai2018learningcombinatorialoptimizationalgorithms,
      title={Learning Combinatorial Optimization Algorithms over Graphs}, 
      author={Hanjun Dai and Elias B. Khalil and Yuyu Zhang and Bistra Dilkina and Le Song},
      year={2018},
      eprint={1704.01665},
      archivePrefix={arXiv},
      primaryClass={cs.LG},
      url={https://arxiv.org/abs/1704.01665}, 
}

@misc{kool2019attentionlearnsolverouting,
      title={Attention, Learn to Solve Routing Problems!}, 
      author={Wouter Kool and Herke van Hoof and Max Welling},
      year={2019},
      eprint={1803.08475},
      archivePrefix={arXiv},
      primaryClass={stat.ML},
      url={https://arxiv.org/abs/1803.08475}, 
}

@misc{kaempfer2019learningmultipletravelingsalesmen,
      title={Learning the Multiple Traveling Salesmen Problem with Permutation Invariant Pooling Networks}, 
      author={Yoav Kaempfer and Lior Wolf},
      year={2019},
      eprint={1803.09621},
      archivePrefix={arXiv},
      primaryClass={cs.LG},
      url={https://arxiv.org/abs/1803.09621}, 
}

@misc{vinyals2017pointernetworks,
      title={Pointer Networks}, 
      author={Oriol Vinyals and Meire Fortunato and Navdeep Jaitly},
      year={2017},
      eprint={1506.03134},
      archivePrefix={arXiv},
      primaryClass={stat.ML},
      url={https://arxiv.org/abs/1506.03134}, 
}

@misc{teo2025depth1eqc,
      title={Understanding the Nature of Depth-1 Equivariant Quantum Circuit}, 
      author={Teo, Jonathan and Lee, Xin Wei and Lau, Hoong Chuin},
      year={2025},
      eprint={2511.10756},
      archivePrefix={arXiv},
      primaryClass={quant-ph},
      url={https://arxiv.org/abs/2511.10756}, 
}

\ifsupp
    \pagebreak
    \appendix
\section{Tour Lengths for Symmetric TSPLIB Instances at most 350 nodes} \label{appendix:tsplib}
\begin{table}[H]
\caption{Comparison of tour lengths and gaps (length/optimal) on TSPLIB instances.}
\label{tab:tsp-tsplib-results}
\centering
\tiny
\setlength{\tabcolsep}{3.2pt}
\renewcommand{\arraystretch}{0.86}
\resizebox{\textwidth}{!}{%
\begin{tabular}{lrrrrrrrrr}
\toprule
& & \multicolumn{2}{c}{EQC D1}
& \multicolumn{2}{c}{PNN-T}
& \multicolumn{2}{c}{PNN-30}
& \multicolumn{2}{c}{PNN-500} \\
\cmidrule(lr){3-4}\cmidrule(lr){5-6}\cmidrule(lr){7-8}\cmidrule(lr){9-10}
Instance & Optimal & Length & Gap & Length & Gap & Length & Gap & Length & Gap \\
\midrule
    burma14 & 3323 & 3998 & 1.203 & 4048 & 1.218 & 4048 & 1.218 & 3920 & 1.180 \\
    ulysses16 & 6859 & 7172 & 1.046 & 9687 & 1.412 & 8267 & 1.205 & 8111 & 1.183 \\
    gr17 & 2085 & 2286 & 1.096 & 2187 & 1.049 & 2187 & 1.049 & 2187 & 1.049 \\
    gr21 & 2707 & 3033 & 1.120 & 3098 & 1.144 & 3098 & 1.144 & 3098 & 1.144 \\
    ulysses22 & 7013 & 7344 & 1.047 & 8352 & 1.191 & 8189 & 1.168 & 8005 & 1.141 \\
    gr24 & 1272 & 1488 & 1.170 & 1493 & 1.174 & 1467 & 1.153 & 1435 & 1.128 \\
    fri26 & 937 & 957 & 1.021 & 1053 & 1.124 & 1005 & 1.073 & 986 & 1.052 \\
    bayg29 & 1610 & 1885 & 1.171 & 1867 & 1.160 & 1867 & 1.160 & 1682 & 1.045 \\
    bays29 & 2020 & 2236 & 1.107 & 2218 & 1.098 & 2218 & 1.098 & 2088 & 1.034 \\
    swiss42 & 1273 & 1574 & 1.236 & 1569 & 1.233 & 1508 & 1.185 & 1418 & 1.114 \\
    att48 & 10628 & 13936 & 1.311 & 12241 & 1.152 & 12164 & 1.145 & 11883 & 1.118 \\
    gr48 & 5046 & 5915 & 1.172 & 5982 & 1.185 & 5759 & 1.141 & 5603 & 1.110 \\
    hk48 & 11461 & 14402 & 1.257 & 12697 & 1.108 & 12473 & 1.088 & 11828 & 1.032 \\
    eil51 & 426 & 468 & 1.099 & 499 & 1.171 & 494 & 1.160 & 469 & 1.101 \\
    berlin52 & 7542 & 9182 & 1.217 & 8919 & 1.183 & 8919 & 1.183 & 8042 & 1.066 \\
    brazil58 & 25395 & 28045 & 1.104 & 27177 & 1.070 & 26868 & 1.058 & 26830 & 1.057 \\
    st70 & 675 & 847 & 1.255 & 801 & 1.187 & 777 & 1.151 & 773 & 1.145 \\
    eil76 & 538 & 636 & 1.182 & 621 & 1.154 & 621 & 1.154 & 587 & 1.091 \\
    pr76 & 108159 & 125703 & 1.162 & 140649 & 1.300 & 133283 & 1.232 & 126825 & 1.173 \\
    rat99 & 1211 & 1497 & 1.236 & 1489 & 1.230 & 1393 & 1.150 & 1341 & 1.107 \\
    kroA100 & 21282 & 26214 & 1.232 & 25003 & 1.175 & 24820 & 1.166 & 24078 & 1.131 \\
    kroB100 & 22141 & 25380 & 1.146 & 28483 & 1.286 & 24960 & 1.127 & 24023 & 1.085 \\
    kroC100 & 20749 & 24757 & 1.193 & 25950 & 1.251 & 24049 & 1.159 & 23772 & 1.146 \\
    kroD100 & 21294 & 26006 & 1.221 & 25454 & 1.195 & 24592 & 1.155 & 23733 & 1.115 \\
    kroE100 & 22068 & 24256 & 1.099 & 26136 & 1.184 & 25417 & 1.152 & 24620 & 1.116 \\
    rd100 & 7910 & 10000 & 1.264 & 9614 & 1.215 & 9598 & 1.213 & 9008 & 1.139 \\
    eil101 & 629 & 781 & 1.242 & 787 & 1.251 & 753 & 1.197 & 736 & 1.170 \\
    lin105 & 14379 & 18669 & 1.298 & 17541 & 1.220 & 17113 & 1.190 & 16195 & 1.126 \\
    pr107 & 44303 & 48264 & 1.089 & 49053 & 1.107 & 48704 & 1.099 & 47161 & 1.065 \\
    pr124 & 59030 & 79345 & 1.344 & 69963 & 1.185 & 66745 & 1.131 & 66745 & 1.131 \\
    bier127 & 118282 & 138563 & 1.171 & 134583 & 1.138 & 133120 & 1.125 & 130833 & 1.106 \\
    ch130 & 6110 & 6722 & 1.100 & 7154 & 1.171 & 7154 & 1.171 & 6814 & 1.115 \\
    pr136 & 96772 & 127375 & 1.316 & 119384 & 1.234 & 115504 & 1.194 & 115504 & 1.194 \\
    pr144 & 58537 & 66996 & 1.145 & 66797 & 1.141 & 64027 & 1.094 & 63890 & 1.091 \\
    ch150 & 6528 & 7503 & 1.149 & 7845 & 1.202 & 7257 & 1.112 & 7076 & 1.084 \\
    kroA150 & 26524 & 34156 & 1.288 & 34537 & 1.302 & 30983 & 1.168 & 30632 & 1.155 \\
    kroB150 & 26130 & 34675 & 1.327 & 35075 & 1.342 & 31506 & 1.206 & 30240 & 1.157 \\
    pr152 & 73682 & 86877 & 1.179 & 89445 & 1.214 & 87579 & 1.189 & 85945 & 1.166 \\
    u159 & 42080 & 55327 & 1.315 & 55070 & 1.309 & 49409 & 1.174 & 47623 & 1.132 \\
    rat195 & 2323 & 2637 & 1.135 & 2677 & 1.152 & 2584 & 1.112 & 2582 & 1.111 \\
    d198 & 15780 & 18882 & 1.197 & 21230 & 1.345 & 20594 & 1.305 & 20207 & 1.281 \\
    kroA200 & 29368 & 34690 & 1.181 & 38233 & 1.302 & 35291 & 1.202 & 34797 & 1.185 \\
    kroB200 & 29437 & 36660 & 1.245 & 35675 & 1.212 & 34990 & 1.189 & 33844 & 1.150 \\
    ts225 & 126643 & 141328 & 1.116 & 151378 & 1.195 & 141620 & 1.118 & 135467 & 1.070 \\
    tsp225 & 3916 & 4721 & 1.206 & 4971 & 1.269 & 4615 & 1.178 & 4615 & 1.178 \\
    pr226 & 80369 & 105677 & 1.315 & 112186 & 1.396 & 103591 & 1.289 & 97077 & 1.208 \\
    gil262 & 2378 & 2930 & 1.232 & 2916 & 1.226 & 2857 & 1.201 & 2853 & 1.200 \\
    pr264 & 49135 & 56359 & 1.147 & 69722 & 1.419 & 67977 & 1.383 & 65215 & 1.327 \\
    a280 & 2579 & 3270 & 1.268 & 3314 & 1.285 & 3262 & 1.265 & 3121 & 1.210 \\
    pr299 & 48191 & 58580 & 1.216 & 67836 & 1.408 & 60588 & 1.257 & 59373 & 1.232 \\
    lin318 & 42029 & 49271 & 1.172 & 54214 & 1.290 & 52258 & 1.243 & 49619 & 1.181 \\
    linhp318 & 41345 & 49271 & 1.192 & 54680 & 1.323 & 52258 & 1.264 & 49619 & 1.200 \\
\midrule
\multicolumn{3}{r}{Mean Gap} & 1.191 & & 1.221 & & 1.172 & & 1.135 \\
\multicolumn{3}{r}{Max Gap} & 1.344 & & 1.419 & & 1.383 & & 1.327\\
\bottomrule
\end{tabular}%
}
\end{table}
\pagebreak
\begin{landscape}
\section{Tours Produced on Adversarial Instances} \label{appendix:adversarial}

\begin{center}
    \captionsetup{hypcap=false}
    \captionof{table}{
        Tour lengths and gaps for EQC Depths 1 to 3, PNN-T, PNN-30 and PNN-500 on Adversarial Instances. The evaluation timing of a Depth $1$ EQC on each instance is used as an upper bound to the runtime of PNN-T on the same instance.
    }
    \label{tab:instance-results}

    \scriptsize
    \setlength{\tabcolsep}{3pt}
    \renewcommand{\arraystretch}{1.12}

    \resizebox{\linewidth}{!}{%
    \begin{tabular}{@{}l r *{6}{r r}@{}}
        \toprule
        \multirow{2}{*}{Instance}
        & \multirow{2}{*}{Optimal}
        & \multicolumn{2}{c}{EQC D1}
        & \multicolumn{2}{c}{EQC D2}
        & \multicolumn{2}{c}{EQC D3}
        & \multicolumn{2}{c}{PNN-T}
        & \multicolumn{2}{c}{PNN-30}
        & \multicolumn{2}{c}{PNN-500} \\

        \cmidrule(lr){3-4}
        \cmidrule(lr){5-6}
        \cmidrule(lr){7-8}
        \cmidrule(lr){9-10}
        \cmidrule(lr){11-12}
        \cmidrule(lr){13-14}

        & & Length & Gap
        & Length & Gap
        & Length & Gap
        & Length & Gap
        & Length & Gap
        & Length & Gap \\
        \midrule

\texttt{cluster10}
& 2.542
& 2.614 & 1.028
& 2.614 & 1.028
& 2.648 & 1.041
& 2.607 & 1.025
& 2.651 & 1.043
& 2.651 & 1.043 \\

\texttt{u-zigzagA10}
& 1.812
& 2.112 & 1.166
& 2.112 & 1.166
& 2.112 & 1.166
& 2.112 & 1.166
& 2.112 & 1.166
& 2.112 & 1.166 \\

\texttt{u-zigzagB10}
& 1.812
& 2.012 & 1.110
& 2.012 & 1.110
& 2.012 & 1.110
& 2.012 & 1.110
& 2.012 & 1.110
& 2.012 & 1.110 \\

\texttt{u10}
& 1.800
& 2.106 & 1.170
& 2.106 & 1.170
& 2.106 & 1.170
& 2.106 & 1.170
& 2.106 & 1.170
& 2.106 & 1.170 \\

\texttt{line-zigzag11}
& 2.903
& 3.334 & 1.149
& 3.334 & 1.149
& 3.334 & 1.149
& 3.334 & 1.149
& 3.334 & 1.149
& 3.334 & 1.149 \\

\texttt{cluster12}
& 2.549
& 2.639 & 1.035
& 2.674 & 1.049
& 2.639 & 1.035
& 2.631 & 1.032
& 2.674 & 1.049
& 2.674 & 1.049 \\

\texttt{wheel13}
& 3.320
& 3.468 & 1.045
& 3.343 & 1.007
& 3.469 & 1.045
& 3.454 & 1.040
& 3.454 & 1.040
& 3.454 & 1.040 \\

\texttt{circle14}
& 3.536
& 3.790 & 1.072
& 3.875 & 1.096
& 4.451 & 1.259
& 3.966 & 1.122
& 4.226 & 1.195
& 4.226 & 1.195 \\

\texttt{maze14}
& 3.294
& 3.600 & 1.093
& 3.366 & 1.022
& 3.366 & 1.022
& 3.600 & 1.093
& 3.600 & 1.093
& 3.600 & 1.093 \\

\texttt{spiral14}
& 3.744
& 3.882 & 1.037
& 3.882 & 1.037
& 3.882 & 1.037
& 3.744 & 1.000
& 3.744 & 1.000
& 3.744 & 1.000 \\

\midrule
Mean Gap
&
&  & 1.090
&  & 1.083
&  & 1.103
&  & 1.091
&  & 1.101
&  & 1.101 \\
Max Gap
&
&  & 1.170
&  & 1.170
&  & 1.259
&  & 1.170
&  & 1.195
&  & 1.195 \\
\bottomrule
    \end{tabular}%
    }
\end{center}
\tourvisualizations{cluster10}
\tourvisualizations{u-zigzagA10}
\tourvisualizations{u-zigzagB10}
\tourvisualizations{u10}
\tourvisualizations{line-zigzag11}
\tourvisualizations{cluster12}
\tourvisualizations{wheel13}
\tourvisualizations{circle14}
\tourvisualizations{maze14}
\tourvisualizations{spiral14}
\end{landscape}

\clearpage

\pagebreak

\fi

\end{document}